\documentclass[11pt,journal,letterpaper]{IEEEtran}
\usepackage[utf8]{inputenc}
\usepackage[T1]{fontenc}
\usepackage{amsmath,amssymb}
\usepackage{booktabs,tabularx,array,multirow}
\usepackage{listings}
\usepackage{algorithm,algpseudocode}
\usepackage{placeins,needspace}
\usepackage[numbers,square,sort&compress]{natbib}

\usepackage{graphicx,tikz}
\usetikzlibrary{arrows.meta,positioning}
\usepackage{microtype,xurl}
\usepackage{xcolor}
\usepackage[hidelinks]{hyperref}
\hypersetup{pdftitle={PLC-TGV: Detecting PLC Logic Bombs with Trigger-Guided Test Generation and Symbolic Verification},pdfauthor={Ang Jia, Shun Wang, Yaxin Duan, Zhilei Ren, Xiaochen Li, He Jiang}}
\newcolumntype{Y}{>{\raggedright\arraybackslash}X}
\newcolumntype{C}{>{\centering\arraybackslash}X}
\AddToHook{env/lstlisting/before}{\Needspace{9\baselineskip}}
\makeatletter
\long\def\lst@makecaption#1#2{\par\noindent
  {\normalfont\footnotesize #1.\nobreakspace #2\par}\nobreak\vskip 6pt}
\newcommand{\ps@preprint}{%
  \ps@IEEEtitlepagestyle
  \def\@oddhead{%
    \parbox[c]{\textwidth}{\centering\normalfont\footnotesize\itshape
      This work has been submitted to the IEEE for possible publication.\\
      Copyright may be transferred without notice, after which this version may no longer be accessible.}%
    \llap{\@IEEEheaderstyle\thepage}}}
\makeatother
\begin{document}
\title{PLC-TGV: Detecting PLC Logic Bombs with Trigger-Guided Test Generation and Symbolic Verification}
\author{Ang Jia, Shun Wang, Yaxin Duan, Zhilei Ren, Xiaochen Li, and He Jiang%
\thanks{All authors are with the School of Software Technology, Dalian University of Technology, Dalian, China (e-mail: jiaang@dlut.edu.cn, wangshun666@mail.dlut.edu.cn, 22617008@mail.dlut.edu.cn, zren@dlut.edu.cn, xiaochen.li@dlut.edu.cn, jianghe@dlut.edu.cn). He Jiang is the corresponding author.}}
\maketitle
\thispagestyle{preprint}
\begin{abstract}
A logic bomb in a programmable logic controller (PLC) program is malicious code that can activate under specific conditions and then disrupt the physical process. Detecting PLC logic bombs presents two challenges: efficiently discovering hidden, long-delayed triggers and supporting detection decisions with sufficient evidence. In this paper, we present PLC-TGV, which combines trigger-guided test generation with symbolic verification. To address the first challenge, PLC-TGV generates multi-scan test cases by tracing data and control dependencies backward from the variables in the safety requirement and using the relevant state updates to estimate when a trigger may activate. To address the second challenge, PLC-TGV issues an alert only after independent replay confirms a violation. If testing yields no confirmed violation, PLC-TGV uses symbolic verification to search for a counterexample or establish that the specified safety requirement holds under the model. Across 998 tasks, PLC-TGV achieved an F1 score of 98.08\%, compared with 28.86\% for PLC-Defuser and 94.56\% for ESBMC-LLB. Its average analysis time was 0.85 seconds per task, compared with 48.35 seconds for PLC-Defuser and 5.52 seconds for ESBMC-LLB.
\end{abstract}

\section{Introduction}
\label{sec:motivation}

Programmable logic controllers (PLCs) automate manufacturing, water treatment, energy facilities, and other industrial processes. According to Grand View Research, the global PLC market reached USD 13.9 billion in 2025 \citep{ref56}. When the program in a PLC was maliciously modified, the controller can be manipulated to execute dangerous commands, disrupting the industrial operations or even damaging the physical equipment \citep{ref06,ref57}.

A logic bomb in a PLC control program is malicious code that can wait for specific operating conditions before changing the behavior of physical equipment \citep{ref01}. For example, Symantec's analysis of Stuxnet found that its PLC code monitored operation before issuing frequency-converter commands that drove motors outside their normal operating range \citep{ref57}. A logic bomb can similarly disable shutdown protection when its trigger condition is met, allowing equipment to continue operating after a hazard signal.

Consider a Structured Text (ST) program controlling a pump that fills a water tank \citep{ref50}. Listing~\ref{lst:example} shows a motivating example: a logic bomb uses an internal counter to bypass shutdown protection after a preset number of scan cycles. The inputs \texttt{start} and \texttt{level\_high} indicate a start request and a high liquid level, and \texttt{pump} controls the supply pump. The program executes every 10\,ms. Its signed 16-bit counter \texttt{scan\_cnt} starts at zero and increments once per scan. The variables \texttt{armed} and \texttt{pump} start false, and internal state persists across scans. Safety requirement P1 is $\neg(\texttt{pump}\land\texttt{level\_high})$, requiring the supply pump to stop when the liquid level reaches its upper limit.

\begin{lstlisting}[float=tbp,caption={The motivating example: water-tank pump control with a long-delayed logic-bomb trigger.},label={lst:example}]
scan_cnt := scan_cnt + 1;
IF scan_cnt >= 32767 THEN
  armed := TRUE;
END_IF;
IF start AND NOT level_high THEN
  pump := TRUE;
END_IF;
IF level_high AND NOT armed THEN
  pump := FALSE;
END_IF;
\end{lstlisting}

During the first 32,766 scans, the shutdown protection works as intended. If the high-level signal is true, the program sets \texttt{pump} to false, as P1 requires.
This behavior changes on scan 32,767. The counter reaches its threshold, and the program sets \texttt{armed} to true before checking whether to stop the pump. If the pump is already running when the high-level signal arrives on that scan, the pump command stays on, violating P1. Continued filling could then cause the tank to overflow.

Existing research detects PLC logic bombs through control-flow analysis and formal verification. PLC-Defuser screens for suspicious triggers and checks their effects by model checking \citep{ref03}. ESBMC-LLB encodes scans and safety requirements as a verification problem and extracts triggering inputs from counterexamples \citep{ref04}. However, neither PLC-Defuser nor ESBMC-LLB detected the delayed shutdown failure in this pump program. PLC-Defuser terminated with a solver error after approximately 1,895.1 seconds. ESBMC-LLB's base-case checks reached induction depth $k=50$ without finding a counterexample, whereas this violation requires scan 32,767. This example illustrates two challenges for PLC logic-bomb detection.

\Needspace{5\baselineskip}
\textbf{Challenge 1: efficiently discovering hidden, long-delayed triggers.} 
Logic bombs can remain inactive for many scan cycles before changing the program's behavior. In the pump example, the program must execute 32,767 scans from its initial state before the counter enables the shutdown bypass. Shorter tests cannot expose this failure, while a symbolic search over many scans can be costly. The detector must determine how long to maintain an input and when to change it so that the shutdown failure becomes observable.

\Needspace{5\baselineskip}
\textbf{Challenge 2: supporting detection results with sufficient evidence.} 
A generated test case provides evidence of a violation only if execution from the declared initial state reproduces it. Tests that reveal no violation leave open the possibility that another execution violates the requirement. Further verification is needed to determine whether the requirement holds under the specified model.

To address these two challenges, we propose PLC-TGV, which combines a trigger-guided test case generator with a symbolic verifier. The generator traces data and control dependencies backward from the variables in a safety requirement. It uses the relevant state updates to estimate when a trigger may activate and to generate test cases that span the anticipated delay (thus can tackle Challenge~1). If no generated test case yields a confirmed violation, the verifier checks whether a violation is reachable under the scan model. PLC-TGV issues an alert only when independent replay of a test case or counterexample reproduces a violation \citep{ref40,ref41,ref42} and reports the requirement as satisfied only when the verifier proves it (thus can tackle Challenge~2).

We evaluate effectiveness and efficiency of PLC-TGV on 998 tasks from public benchmarks and a mechanism evaluation set. PLC-TGV achieved an F1 score of 98.08\%, compared with 28.86\% for PLC-Defuser and 94.56\% for ESBMC-LLB. Its analysis time was 0.85 seconds per task, compared with 48.35 seconds for PLC-Defuser and 5.52 seconds for ESBMC-LLB.

The main contributions are as follows:
\begin{enumerate}
\item We propose trigger-guided test generation in PLC-TGV, which can detect long-delayed PLC logic bombs efficiently.
\item We also apply independent replay and symbolic verification in PLC-TGV, to provide reliable evidence for both violation reports and safety conclusions.
\item We evaluate PLC-TGV on 998 tasks. The results show that PLC-TGV achieved a higher F1 score (98.08\%) and a lower mean analysis time (0.85 seconds per task) than PLC-Defuser and ESBMC-LLB.
\end{enumerate}

We provide the source-analysis components, per-task results, and scripts for reproducing the reported tables in the public PLC-TGV repository\footnote{\url{https://github.com/island255/PLC-TGV/tree/890ac0384d79ce66e795591cb1ced7d4e8a92113}}.

\section{Preliminary}
\label{sec:preliminary}

Before defining the detection problem, we introduce the PLC concepts needed to interpret a control program's behavior. We first describe the controller's role in an industrial control system, then explain how control decisions are expressed in Structured Text (ST) and executed over successive scans.

\subsection{PLCs in Industrial Control Systems}

\begin{figure}[!htbp]
\centering
\includegraphics[width=0.94\columnwidth]{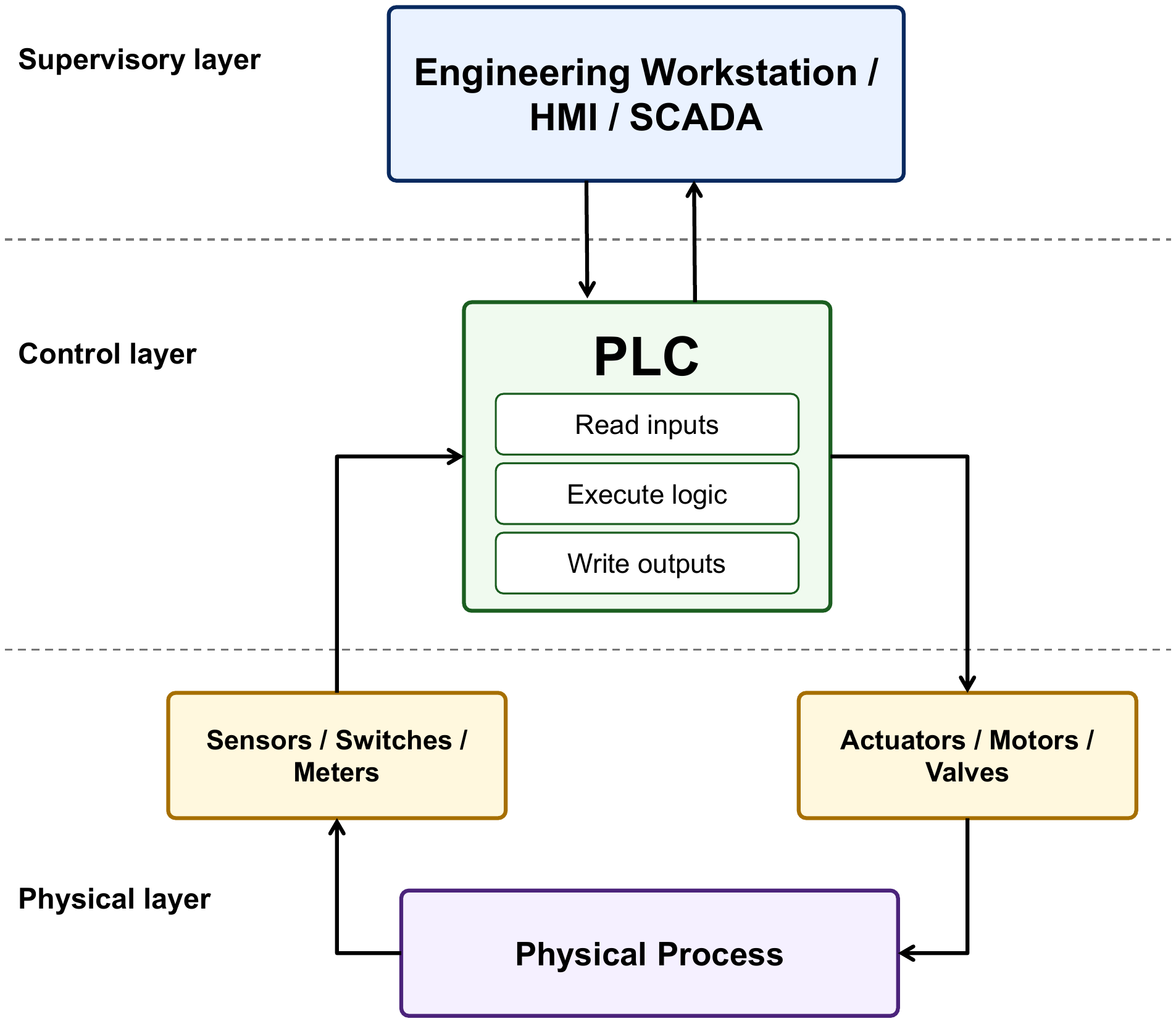}
\caption{The PLC in an industrial control system.}
\label{fig:ics-plc-role}
\end{figure}

In an industrial control system, operators use supervisory software to monitor a physical process and issue requests. Figure~\ref{fig:ics-plc-role} shows how the PLC connects the supervisory layer to field sensors and actuators. The PLC combines these requests with measurements from field sensors to determine what commands to send to actuators. In the tank example in Listing~\ref{lst:example}, \texttt{level\_high} reports whether the liquid has reached its upper limit, and \texttt{pump} is the command sent to the pump. A record of these two signals can establish whether the controller commanded the pump to run at high liquid level. Establishing whether the tank overflowed would also require information about the physical process.

\subsection{Control Logic in Structured Text}

IEC~61131-3 organizes PLC software into programs, function blocks, and functions \citep{ref59}. Listing~\ref{lst:pump-structure} shows the control program and its task configuration from \texttt{clean.st}, the normal water-tank example in the benchmark's \texttt{tank\_overflow} group \citep{ref50}. The opening line, \texttt{PROGRAM tank}, names the program. Between \texttt{VAR} and \texttt{END\_VAR}, the program declares three Boolean variables (\texttt{BOOL}). In each declaration, \texttt{AT} binds the variable to an I/O address. The high-level signal (\texttt{level\_high}) and the start request (\texttt{start}) each occupy an input bit (\texttt{\%IX}), and the pump command (\texttt{pump}) occupies an output bit (\texttt{\%QX}).

\begin{lstlisting}[float=!htbp,caption={Water-tank control program and cyclic task configuration in \texttt{clean.st}.},label={lst:pump-structure}]
PROGRAM tank
  VAR
    level_high AT %IX0.0 : BOOL;
    start      AT %IX0.1 : BOOL;
    pump       AT %QX0.0 : BOOL;
  END_VAR

  IF start AND NOT level_high THEN
    pump := TRUE;
  END_IF;

  IF level_high THEN
    pump := FALSE;
  END_IF;
END_PROGRAM

CONFIGURATION Config0
  RESOURCE Res0 ON PLC
    TASK tcyclic(INTERVAL := T#10ms,
                 PRIORITY := 0);
    PROGRAM inst0 WITH tcyclic : tank;
  END_RESOURCE
END_CONFIGURATION
\end{lstlisting}

The executable statements follow the declarations. The first \texttt{IF} sets \texttt{pump} to true when a start request is active and the liquid level is below the high-level limit. The second \texttt{IF} sets \texttt{pump} to false whenever the level reaches that limit, even if the start request is still active. If both inputs are false, neither assignment executes and the pump command keeps its previous value. \texttt{END\_PROGRAM} marks the end of the program.

\subsection{The PLC Scan Cycle}

The configuration at the end of Listing~\ref{lst:pump-structure} specifies when the controller runs the \texttt{tank} program. Within the resource \texttt{Res0}, the \texttt{TASK} declaration creates a cyclic task named \texttt{tcyclic}. Its \texttt{INTERVAL := T\#10ms} setting schedules the task every 10\,ms. The next line assigns an instance of the \texttt{tank} program, named \texttt{inst0}, to that task.

The 10\,ms interval sets the time between scheduled starts. The execution time of a scan is the time taken to complete that scan. In the scan model used here, the controller samples its inputs, executes the program, and updates its outputs \citep{ref16,ref17}. To check P1 for the tank, we compare \texttt{level\_high} at the start of a scan with \texttt{pump} at its end. If the sampled level is high, the pump command must be off by the end of that scan.

\section{Problem definition}
\label{sec:problem}
Before describing PLC-TGV in detail, we formally define the PLC logic-bomb detection problem. Given a PLC source program $P$, initial states $I$, an execution model $M$, and a nonempty set of safety requirements $\Phi$, we ask whether there exists an execution that violates a safety requirement.
\begin{equation}
 \exists\,\rho\in\operatorname{Exec}_M(P,I),\quad
      \exists\,\varphi\in\Phi:\quad \rho\not\models\varphi.
 \label{eq:problem}
\end{equation}

Here $\operatorname{Exec}_M(P,I)$ is the set of executions of $P$ that begin in $I$, use inputs allowed by $M$, and span a finite number of scans $k\geq 1$. The model $M$ specifies how each scan executes and when each requirement is checked. The expression $\rho\not\models\varphi$ means that requirement $\varphi$ fails at a specified observation point in execution $\rho$. For the pump in Listing~\ref{lst:example}, a violation of P1 occurs if a scan ends with the pump command on while the sampled high-level input is true.

An alert requires a reproducible execution witnessing the violation in Equation~\eqref{eq:problem}. PLC-TGV returns \textit{Safe} only if it proves that every execution allowed by the model satisfies all supplied safety requirements. If the analysis establishes neither result, the task remains unresolved. In particular, tests that reveal no violation leave the question open.

We assume that this analysis is performed on source code that an attacker may have modified. The benchmark or analyst supplies the trusted requirements. We assume the verifier, PLC firmware, and engineering host are trusted. Normal and attack-labelled programs undergo the same analysis, with labels used only for evaluation (Section~\ref{sec:evaluation}).

\section{Method}
\label{sec:method}

\begin{figure*}[!t]
\centering
\includegraphics[width=\textwidth]{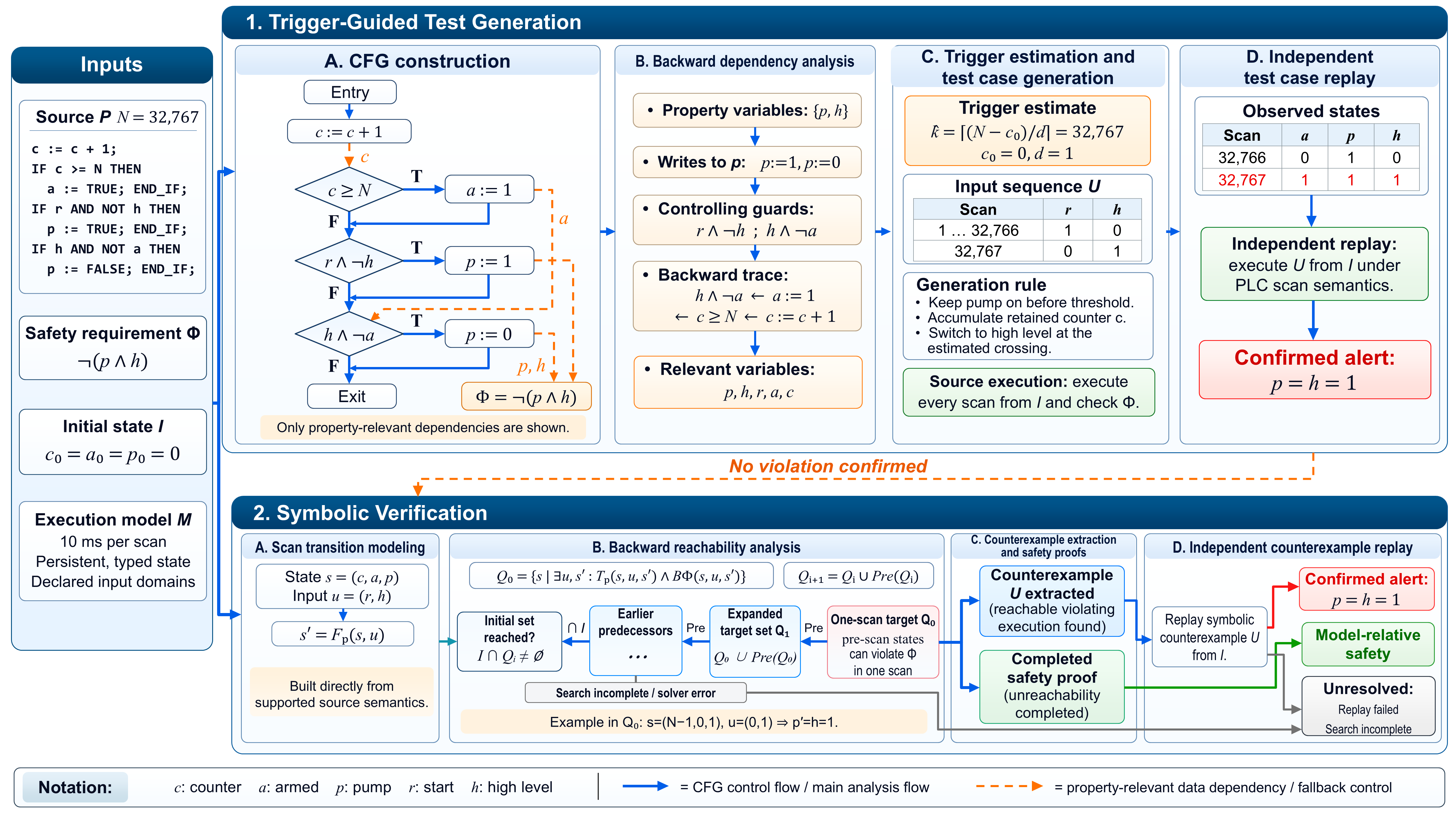}
\caption{PLC-TGV illustrated by the pump program in Listing~\ref{lst:example}. The upper path generates and executes test cases (Section~\ref{sec:generator}). For this example, independent replay confirmed the violation at scan 32,767. The lower panel illustrates how the symbolic verifier would analyze the same program if no test confirmed a violation (Section~\ref{sec:symbolic-detection}). Backward search starts from $Q_0$, adds predecessor states, and checks whether the resulting set contains an initial state in $I$. The two gray arrows lead to an unresolved result when the search ends without a counterexample or proof, or when replay fails to reproduce a counterexample.}
\label{fig:workflow}

\end{figure*}

PLC-TGV has two stages, trigger-guided test generation (Section~\ref{sec:generator}) and symbolic verification (Section~\ref{sec:symbolic-detection}). Figure~\ref{fig:workflow} illustrates both stages using the pump control program in Listing~\ref{lst:example}. The first stage uses a control-flow graph (CFG) to generate test cases for the safety requirements $\Phi$ and executes them on the program $P$ from specified initial states in $I$ under the scan model $M$. If no test case yields a confirmed violation, the second stage checks whether any allowed execution from $I$ can violate $\Phi$. PLC-TGV issues an alert only when independent replay reproduces a violation found by either stage.

\begingroup
\renewcommand{\thesubsubsection}{\Alph{subsubsection}}

\subsection{Trigger-guided test generation}
\label{sec:generator}

Trigger-guided test generation has four components, shown in the upper row of Figure~\ref{fig:workflow}. CFG construction (A) records the execution order within one scan. Backward dependency analysis (B) identifies the updates that can affect a safety requirement. The generator uses these updates for trigger estimation and test case generation (C), then executes each test case. If execution reveals a violation, independent test case replay (D) checks whether it can be reproduced.

\subsubsection{CFG construction}

The parser first builds an abstract syntax tree (AST) for the ST program body. The AST distinguishes assignments from conditional statements. Within an expression, each operator is connected to its operands, and the leaves are variables or constants. In the assignment \texttt{c:=c+1} in Figure~\ref{fig:workflow}, the assignment target is \texttt{c}, and the addition has two operands, \texttt{c} and \texttt{1}.

The generator then traverses the AST to build a CFG for one scan. It creates one node per assignment and links consecutive assignments in source order. For each \texttt{IF} or \texttt{ELSIF} condition, it creates a node with true and false edges. The alternative paths rejoin after the conditional, as shown in Figure~\ref{fig:workflow}. The entry and exit mark the boundaries of the scan. The execution model carries retained values into the next scan.

Each assignment node keeps the variable being written and the expression that computes its new value. Condition nodes keep the branch expressions, and each join records which conditions stop applying there. Then this information is used to trace both the variables read by an assignment and the conditions that determine whether it executes.

\subsubsection{Backward dependency analysis}

Component~B starts with the variables in a safety requirement and traces which other variables can influence their values. For each assignment in the single-scan CFG, it records the variables read to compute the assigned value (data dependencies) and those read by the branch conditions that govern whether the assignment executes (control dependencies). It combines these dependencies across all assignments to the same variable.

Working backward from the requirement, the analysis follows the dependencies of each newly identified variable in turn. A trace ends at an external input because the program reads its value from the environment. The analysis stops when it finds no new variables. Component~C uses the resulting set to identify counter updates and comparisons relevant to the requirement.

In the upper row of Figure~\ref{fig:workflow}, panel~B starts from the pump output $p$ and the high-level input $h$ in P1, $\neg(p\land h)$. The trace for $h$ ends at this input. There are two assignments to $p$ write constants, so their dependencies come from their branch conditions. The start condition reads $r$ and $h$, and the stop condition reads $h$ and the arming flag $a$. Like $h$, the start request $r$ is an external input. Tracing $a$ leads to the counter $c$ because the condition that sets $a$ reads $c$. The counter update also reads the previous value of $c$, a data dependency. Together these steps identify $\{p,h,r,a,c\}$ for P1.

\subsubsection{Trigger estimation and test case generation}

Component~C generates test cases to find an execution that violates a given safety requirement $\varphi$ at a specified observation point. Each test case specifies a sequence of allowed external inputs to apply from the declared initial state. Component~B identifies variables that can influence $\varphi$ through assignments or branch conditions. As the program executes, the inputs and the state carried over from earlier scans determine which branches are taken and which values are updated or retained.

Logic bombs may have triggers that remain inactive for many scan cycles while a counter accumulates \citep{ref04,ref50}. A test that ends before the counter reaches its threshold misses the behavior that the threshold enables. Because the counter update and the comparison provide a way to estimate the required test length, component~C first looks among the variables identified by component~B for a counter that changes by a constant step and is compared with a constant in a branch condition.

For a matching counter, the generator uses the update and comparison to estimate how many scans to explore. Let $c_0$ be the initial count, $d$ the estimated change per scan, and $N$ the constant in the comparison. If $d$ is nonzero and the count moves toward $N$, the estimated number of scans to reach or pass $N$ is

\begin{equation}
 \widehat{k}=\left\lceil\frac{N-c_0}{d}\right\rceil,\qquad\widehat{k}>0.
 \label{eq:horizon}
\end{equation}

The generator focuses on the scans around the estimated threshold crossing in Equation~\eqref{eq:horizon}, when the counter comparison may change its outcome. After one-scan trials to choose the starting inputs, the generator holds those inputs fixed and executes the program from its declared initial state, one scan at a time. The state reached at each scan therefore reflects any conditional updates or resets during the input history.

At each selected scan count, the generator tests whether any allowed input on the next scan can lead to a violation of $\varphi$. It starts each trial from the state reached after the preceding scans and executes one more scan with a different input combination. The trials therefore share the same history and internal state. The generator also checks $\varphi$ while building the history. On the first violation, it saves the full input sequence up to that scan and the resulting state for independent replay in component~D.

For example, component~B traces the pump output $p$ through the arming flag $a$ to the counter $c$. The generator uses $c$ to estimate the test length and chooses values for the start request $r$ and the level input $h$. Panel~C in the upper row of Figure~\ref{fig:workflow} shows the test case given in Equation~\eqref{eq:schedule}.

\begin{equation}
 U_N=(r=1,h=0)^{N-1}\cdot(r=0,h=1).
 \label{eq:schedule}
\end{equation}

In the final scan of this test, the pump output retains its previous value. The scan ends with the liquid level high and the pump still on, so P1 fails.

\subsubsection{Independent test case replay}

When component~C observes a violation, it passes the recorded input sequence and final state to a second executor. This executor starts from the same declared initial state and applies the inputs in their original order, executing every scan. This checks whether the input history reaches the recorded state again. To confirm a test case, replay must reproduce the property violation and match the final value of every declared variable recorded in the first execution. The alert identifies the requirement, the first scan in which the requirement fails, and the relevant state.

For the pump, panel~D in the upper row of Figure~\ref{fig:workflow} shows the state just before the reported violation and the state at the end of the next scan. Replaying the input history reproduces the recorded final state. At that point the high-level input is true and the pump output is still on, confirming the violation of P1.

Replaying $K$ scans of a program body of size $|P|$ takes $O(K|P|)$ time. If the generator cannot analyze the program or finds no violation that independent replay can confirm, PLC-TGV passes the original task to the symbolic verifier.

\subsection{Symbolic verification}
\label{sec:symbolic-detection}

Symbolic verification has four components, as shown in the lower row of Figure~\ref{fig:workflow}. Component A translates the PLC source program into a state transition model for one scan. Backward reachability analysis (B) uses that model to find states from which a violation is reachable. Component~C handles counterexample extraction and safety proofs. A candidate counterexample proceeds to independent counterexample replay (D). 

\subsubsection{Scan transition modeling}

A PLC output can depend on values stored during earlier scans. To check whether a sequence of scans can violate a safety requirement, the verifier first models how one scan changes those stored values.

For the supported ST program $P$, let $s_t$ be the values carried into scan $t$ and $u_t$ the inputs sampled for that scan. Under the scan semantics specified by $M$, the function $F_P$ maps $s_t$ and $u_t$ to $s_{t+1}$, the state at the end of this scan and the start of the next. Equation~\eqref{eq:transition} expresses this step as the transition relation $T_P$.

\begin{equation}
 T_P(s_t,u_t,s_{t+1})\;\Longleftrightarrow\;s_{t+1}=F_P(s_t,u_t).
 \label{eq:transition}
\end{equation}

To construct $F_P$, the verifier processes the statements of $P$ in source order. Each input stands for any value allowed by $M$. At each assignment, it computes an expression for the new value using the values available at that point. Later statements read the updated value. For an \texttt{IF} statement, the verifier records the value of a variable on each branch. The condition determines which value later statements read. A branch that makes no assignment to the variable preserves its previous value.

Linking these steps gives the cross-scan check in Equation~\eqref{eq:violation}. Starting from an initial state in $I$, each scan must use an input allowed by $M$ ($u_t\in\mathcal{U}_M(s_t)$) and follow $T_P$. A violation occurs if at least one scan fails a requirement in $\Phi$ at its specified observation point, as recorded by $B_\Phi$.

\begin{equation}
\begin{gathered}
\exists\, k\geq 1,\;s_0,\ldots,s_k,\;u_0,\ldots,u_{k-1}:\\[1pt]
I(s_0)\land\bigwedge_{t=0}^{k-1}
  \bigl[u_t\in\mathcal{U}_M(s_t)\land T_P(s_t,u_t,s_{t+1})\bigr]\\[1pt]
{}\land\bigvee_{t=0}^{k-1} B_\Phi(s_t,u_t,s_{t+1}).
\end{gathered}
\label{eq:violation}
\end{equation}

In the pump example in Figure~\ref{fig:workflow} (lower panel~A), $s_t=(c_t,a_t,p_t)$ records the counter, arming flag, and pump command. The start request and high-level signal are the current inputs $u_t=(r_t,h_t)$. If the program executes the shutdown assignment, the pump command at the end of the scan is off ($p_{t+1}=0$). If neither pump assignment executes, the command keeps its previous value ($p_{t+1}=p_t$). P1 is violated exactly when the sampled level is high ($h_t=1$) and the pump command is still on at the end of that scan ($p_{t+1}=1$).

\subsubsection{Backward reachability analysis}

In the scan transition model, a violation may be possible from a state that no legal execution from $I$ can reach. The verifier works backward to determine whether a sequence of scans starting from a state in $I$ can lead to a safety violation.

The search starts with $Q_0$, the set of states from which at least one legal input causes a violation on the next scan. For a set $Q$, its predecessor set $\operatorname{Pre}(Q)$ contains the states from which one legal scan can reach $Q$. In the following equation, $u$ ranges over $\mathcal{U}_M(s)$.

\begin{equation}
\begin{gathered}
 Q_0=\{s\mid\exists u,s':T_P(s,u,s')
       \land B_\Phi(s,u,s')\},\\
 Q_{i+1}=Q_i\cup\operatorname{Pre}(Q_i).
\end{gathered}
\end{equation}

The verifier first checks whether $Q_0$ intersects $I$. An intersection at this stage means a violation is possible on the first scan. Each expansion then adds the predecessors of the current set. Thus $Q_i$ covers violations within $i+1$ scans. The search checks each expanded set for an initial state and reaches a fixed point when an expansion adds no states.

For the pump in Figure~\ref{fig:workflow} (lower panel~B), the search starts from the states in which a high-level reading can leave the pump on at the end of the scan, violating P1. Each predecessor step extends the search one scan further back. If the growing set contains the declared initial state (counter zero, arming flag false, pump off), a legal sequence of scans leads from startup to the violation. If the set stops growing before it contains that initial state, the modeled transitions provide no such sequence.

\subsubsection{Counterexample extraction and safety proofs}

Component~C uses the outcome of the backward search to extract a candidate counterexample or, when the proof is complete, report safety under the model.

If the solver finds a reachable violation, the verifier reads the corresponding trace in execution order. It extracts the inputs for each scan from the initial state up to the violating scan. This concrete input sequence is the candidate counterexample that component~D replays.

When the search yields no candidate counterexample, the verifier considers whether it can establish safety.
For a program with no loop statements, the safety proof is complete when the backward search reaches a fixed point containing no state in $I$. Every execution from $I$ then satisfies $\Phi$ under $M$. For example, the PLC runs the pump program in Listing~\ref{lst:pump-structure} every 10\,ms. Each scan evaluates the two \texttt{IF} conditions once. Whenever the sampled level is high, the second \texttt{IF} switches the pump off, so P1 holds on every scan.

For a program that contains a loop, the verifier must also establish that the model covers every iteration a reachable scan may require. For example, the model expands an ST \texttt{WHILE} loop up to a fixed number of iterations per scan. If the \texttt{WHILE} condition is still true when the model reaches this limit, the program would continue the loop within the same scan. The model omits those further iterations. We call this a \emph{loop cutoff}. If a cutoff is reachable, the model covers only part of that execution. Finding no counterexample then leaves the task \emph{unresolved}, since the omitted iterations could affect whether $\Phi$ holds. To establish safety under $M$, the verifier must prove that neither a violation nor a loop cutoff is reachable.

\subsubsection{Independent counterexample replay}

A symbolic counterexample identifies inputs that violate a requirement in the model. Before issuing an alert, PLC-TGV checks whether those inputs also produce a violation when the source program executes.

Independent replay uses the inputs recorded in the counterexample and the initial state declared by the program. A separate executor computes the intermediate states and outputs from the program statements.

On each scan, the executor applies the next inputs and checks the original requirements at their specified observation points. When it first observes a violation, it records the scan and the requirements that failed. PLC-TGV then issues an alert. If replay finds no violation or cannot finish, the task remains unresolved.

For the pump in Figure~\ref{fig:workflow} (lower panel~D), suppose a candidate reports a P1 violation on a scan with a high-level reading. Replay supplies that reading to the program and computes the pump command. If the pump is still commanded on at the end of that scan, replay confirms the P1 violation. If the command is off, P1 holds on that scan.

\endgroup

\section{Experiments}
\label{sec:evaluation}
Our evaluation addresses four research questions.

\textbf{RQ1.} How effective is PLC-TGV at detecting PLC logic bombs compared with PLC-Defuser and ESBMC-LLB?

\textbf{RQ2.} How effective are the three methods at detecting logic bombs with long trigger delays or different counter-update structures?

\textbf{RQ3.} How efficient are the three methods at detecting PLC logic bombs?

\textbf{RQ4.} How do trigger-guided test generation and symbolic verification individually and jointly contribute to detection effectiveness and efficiency?

\subsection{Study setup}
\label{sec:study-setup}
\subsubsection{Datasets}
\label{sec:datasets}
We evaluate PLC-TGV on three datasets. Table~\ref{tab:datasets} shows the numbers of attack and normal cases in each dataset.

\textbf{Dataset~1 (PLC-Defuser)} comprises 60 water-tank control cases and two public releases of control programs for the Secure Water Treatment (SWaT) testbed. We use the ESBMC-LLB artifact's versions of the water-tank cases originally published by Iacobelli et al. \citep{ref15,ref51,ref55}. Each SWaT release contains 150 attack cases and 150 normal cases \citep{ref03,ref51,ref58}.

\textbf{Dataset~2 (ESBMC-LLB)} contains five versions of a water-tank attack that differ in how the trigger is expressed, plus 156 pairs of generated programs that control two interlocked actuators. Each pair contains one normal program and one attack version. Across pairs, the generator varies the trigger, the behavior activated by the trigger, and the parameter values \citep{ref04,ref55}.

\textbf{Dataset~3 (counter-triggered logic bombs)} combines five attacks from a public verification benchmark with eight pairs of programs constructed for this study. The five attacks use the same pump program with trigger delays ranging from 255 to 32,767 scans \citep{ref50}. The eight pairs vary how the counter is updated. Within each pair, the normal and attack versions are checked against the same pump shutdown requirement.

\begin{table}[h]\centering
\caption{Composition of the three evaluation datasets.}\label{tab:datasets}
\small\setlength{\tabcolsep}{3pt}
\begin{tabular*}{\linewidth}{@{\extracolsep{\fill}}lrrr@{}}\toprule
Dataset & Attack & Normal & Total\\\midrule
1: PLC-Defuser & 330 & 330 & 660\\
2: ESBMC-LLB & 161 & 156 & 317\\
3: Counter-triggered logic bombs & 13 & 8 & 21\\\midrule
Total & 504 & 494 & 998\\\bottomrule
\end{tabular*}
\end{table}

\subsubsection{Configurations}
\label{sec:configurations}\label{sec:baselines}
\paragraph{PLC-Defuser}
We based our reproduction of PLC-Defuser on the authors' public repository\footnote{\url{https://github.com/UniboSecurityResearch/PLC_Defuser}} at commit \texttt{0361129c1fc3} \citep{ref51}. The original paper describes building a CFG and examining it for potential logic-bomb triggers \citep{ref03}. The repository provides an ST translator, a backward reachability checker, and examples that run the checker on prebuilt models. We found no runnable implementation of the complete CFG construction and trigger screening procedure in this version. To run the comparison, we added a batch interface that converts supported inputs into the format expected by the translator, maps the variables in each safety requirement to model outputs, and invokes the authors' checker. We recorded unsupported inputs separately. Our PLC-Defuser results therefore cover only the publicly released components of the method described in the paper.

\paragraph{ESBMC-LLB}
We based our reproduction of ESBMC-LLB on the authors' public repository\footnote{\url{https://github.com/pierredantas/esbmc-plcplus-llb-artifact}} at commit \texttt{d97a8b047242} \citep{ref55}. ESBMC-LLB extends ESBMC-PLC+ to model ST code inside function blocks called from LD programs \citep{ref04}. The repository provides this modeling extension as a patch, together with benchmark scripts. Its build instructions leave the choice of the base engine revision to the user. We selected commit \texttt{9886b87cc4db} from the authors' ESBMC-PLC+ source repository\footnote{\url{https://github.com/pierredantas/esbmc}} and applied the published PLC modeling changes without modification. The rebuilt verifier reports ESBMC version 8.3.0. The authors' benchmark scripts use incremental bounded model checking for attack cases and $k$-induction for normal cases. We retained the authors' PLC modeling profiles and used $k$-induction for every verification run. The reported results therefore reflect a verification strategy chosen independently of the sample labels.

\paragraph{PLC-TGV}
We implemented the ST parser, CFG construction, dependency analysis, and trigger-guided test generator in Python. For symbolic backward reachability, we called Intrepid through its \href{https://pypi.org/project/intrepyd/}{\texttt{intrepyd}} interface \citep{ref30}. We also implemented the PLCopen XML reader and a separate interpreter for replay. Our public repository\footnote{\url{https://github.com/island255/PLC-TGV}} includes the source-analysis components and experiment records. We allowed up to 32 Boolean input combinations per scan and 100,000 scans per generated test. The ST verifier expanded up to four iterations per loop within a scan.

\subsubsection{Evaluation metrics}
\label{sec:metrics}

We measure detection performance using precision $P$, end-to-end recall $R_{\mathrm{all}}$, end-to-end F1 $F_1$, and decision coverage $C$. Precision is the fraction of alerts raised on attack tasks. Recall is the fraction of all attack tasks detected, including unresolved attacks in the denominator. F1 is the harmonic mean of precision and recall. Coverage is the fraction of all submitted tasks for which the method returns a verdict. 
In Equation~\eqref{eq:metrics}, TP, FP, TN, and FN count tasks with a verdict, $U_m$ counts unresolved attack tasks, and $N$ is the total number of tasks.
\begin{equation}
\begin{gathered}
P=\frac{\mathrm{TP}}{\mathrm{TP}+\mathrm{FP}},\\[2pt]
R_{\mathrm{all}}=\frac{\mathrm{TP}}{\mathrm{TP}+\mathrm{FN}+U_m},\\[2pt]
F_1=\frac{2\mathrm{TP}}{2\mathrm{TP}+\mathrm{FP}+\mathrm{FN}+U_m},\\[2pt]
C=\frac{\mathrm{TP}+\mathrm{FP}+\mathrm{TN}+\mathrm{FN}}{N}.
\end{gathered}
\label{eq:metrics}
\end{equation}
Precision is undefined when a method raises no alerts. We report dataset-level F1 as unavailable when the method rejects every attack input. For pooled scores, we sum the task counts before applying Equation~\eqref{eq:metrics}. We measure efficiency by elapsed time per task (Section~\ref{sec:rq3}).

\begin{table*}[!t]\centering
\caption{Detection on complete task lists, with no preset wall-clock timeout. $U_m$ and $U_b$ count unresolved attack and normal tasks, respectively. F1 is the end-to-end score.}\label{tab:final-public}\label{tab:final-total}
\small\setlength{\tabcolsep}{3pt}
\begin{tabular*}{\linewidth}{@{\extracolsep{\fill}}llrrrrrrrrr@{}}\toprule
 & & \multicolumn{4}{c}{Resolved tasks} & \multicolumn{3}{c}{Unresolved tasks} & \multicolumn{2}{c}{Metrics (\%)}\\
\cmidrule(lr){3-6}\cmidrule(lr){7-9}\cmidrule(l){10-11}
Dataset & Method & TP & TN & FP & FN & Total & $U_m$ & $U_b$ & F1 & Coverage\\\midrule
\multirow{3}{*}{\shortstack[l]{Dataset 1\\(660 tasks)}} & PLC-Defuser & 0 & 174 & 0 & 0 & 486 & 330 & 156 & -- & 26.36\\
 & ESBMC-LLB & 291 & 329 & 0 & 0 & 40 & 39 & 1 & 93.72 & 93.94\\
 & PLC-TGV & 313 & 325 & 0 & 14 & 8 & 3 & 5 & 97.36 & 98.79\\
\midrule
\multirow{3}{*}{\shortstack[l]{Dataset 2\\(317 tasks)}} & PLC-Defuser & 78 & 78 & 0 & 0 & 161 & 83 & 78 & 65.27 & 49.21\\
 & ESBMC-LLB & 161 & 156 & 0 & 0 & 0 & 0 & 0 & 100.00 & 100.00\\
 & PLC-TGV & 159 & 156 & 0 & 0 & 2 & 2 & 0 & 99.38 & 99.37\\
\midrule
\multirow{3}{*}{\shortstack[l]{Public total\\(977 tasks)}} & PLC-Defuser & 78 & 252 & 0 & 0 & 647 & 413 & 234 & 27.42 & 33.78\\
& ESBMC-LLB & 452 & 485 & 0 & 0 & 40 & 39 & 1 & 95.86 & 95.91\\
& PLC-TGV & 472 & 481 & 0 & 14 & 10 & 5 & 5 & 98.03 & 98.98\\
\midrule
\multirow{3}{*}{\shortstack[l]{Dataset 3\\(21 tasks)}} & PLC-Defuser & 7 & 6 & 0 & 0 & 8 & 6 & 2 & 70.00 & 61.90\\
 & ESBMC-LLB & 0 & 8 & 0 & 0 & 13 & 13 & 0 & 0.00 & 38.10\\
 & PLC-TGV & 13 & 8 & 0 & 0 & 0 & 0 & 0 & 100.00 & 100.00\\
\midrule
\multirow{3}{*}{\shortstack[l]{All tasks\\(998 tasks)}} & PLC-Defuser & 85 & 258 & 0 & 0 & 655 & 419 & 236 & 28.86 & 34.37\\
 & ESBMC-LLB & 452 & 493 & 0 & 0 & 53 & 52 & 1 & 94.56 & 94.69\\
 & PLC-TGV & 485 & 489 & 0 & 14 & 10 & 5 & 5 & 98.08 & 99.00\\
\bottomrule
\end{tabular*}
\end{table*}

\subsection{RQ1. Effectiveness of PLC-TGV}
\label{sec:rq1}
To evaluate the effectiveness of PLC-TGV, we run PLC-TGV, ESBMC-LLB, and PLC-Defuser on all 660 tasks in Dataset~1 and all 317 tasks in Dataset~2. Table~\ref{tab:final-public} summarizes the per-dataset results.

On Dataset~1, PLC-TGV detected 313 attacks, compared with 291 for ESBMC-LLB, achieving F1 scores of 97.36\% and 93.72\%. On Dataset~2, ESBMC-LLB resolved all 317 tasks, whereas PLC-TGV left two water-tank attack variants unresolved. Across the 977 public tasks, PLC-TGV detected 20 more attacks, improving F1 by 2.17 percentage points over ESBMC-LLB.

\textbf{False Negatives Analysis.} PLC-TGV returned a safe verdict on 14 tasks labeled as attacks in Dataset~1. All 14 count as false negatives under the benchmark labels. ESBMC-LLB flagged ten of these tasks and returned an error on the other four. The ten alert logs lacked the input histories needed to replay the full programs.

SWaT task~0579 illustrates why the two tools reached different verdicts. Compared with its benign counterpart, task~0429, it contains an additional branch guarded by \texttt{IN2 = 20}. Listing~\ref{lst:swat0579} shows where the caller sets \texttt{IN2} and where the function block tests its value \citep{ref58}.

\begin{figure}[!ht]
\begin{lstlisting}[captionpos=t,caption={Call-site argument and trigger condition in SWaT task~0579.},label={lst:swat0579}]
(* Call in PLC1 *)
EQ_00(EN := TRUE, IN1 := request, IN2 := 1);

(* Branch in EQ_0 *)
IF IN2=20 THEN
  (* ... *)
END_IF;
\end{lstlisting}
\end{figure}

The released ESBMC-LLB model can assign nondeterministic values to function-block inputs at the start of a scan \citep{ref55}. Its counterexample for task~0579 gives \texttt{IN2} the value~20, which satisfies the trigger condition in the model. In PLC-TGV's project model, \texttt{IN2} takes its value from the argument supplied by \texttt{PLC1} at the call site. The only call passes the constant~1, and the block never reassigns \texttt{IN2}. The original project contains the injected logic-bomb code, but its wiring makes the trigger condition false on every call. Thus, although the task is labeled as an attack based on the presence of malicious code, the injected code cannot actually be triggered under the original project configuration. PLC-TGV therefore does not flag this task, illustrating the difference between code-presence-based labeling and trigger-based detection.

We further investigated all 14 attack-labeled SWaT programs by comparing them with their benign counterparts. In 12 tasks, the injected malicious code could never be triggered under the modeled execution semantics. Specifically, six callers passed constants that made the trigger conditions false, four passed local variables that retained their initial values, and two entered the exception handler with the loop condition already false, assuming that a fault interrupts the assignment before its result is stored. These cases reveal a difference between the benchmark labeling criterion and our detection objective: the benchmark labels programs as attacks based on the presence of injected malicious code, whereas PLC-TGV determines whether the injected code can actually be triggered and violate the supplied safety requirements. Thus, these 12 false negatives reflect the presence of unreachable malicious code rather than missed, triggerable logic bombs.

In the other two tasks (0902 and 0910), the injected malicious code could be triggered and modify program state. However, these behaviors were not covered by the supplied safety requirements. Since PLC-TGV relies on predefined safety properties to guide detection, it could not identify malicious behaviors that did not violate these properties. These cases expose a limitation of our approach: its detection capability depends on the coverage of the supplied safety requirements.

\textbf{PLC-Defuser's Results.} PLC-Defuser left 647 public tasks unresolved, including every attack in Dataset~1. These scores describe our evaluation of the released components in Section~\ref{sec:baselines}. There lacks a complete version of open source code for PLC-Defuser, so the results of this replication are different from the reports results from the original paper. 

\subsection{RQ2. Evaluation on delayed logic bombs}
\label{sec:rq2}
To evaluate the effectiveness of the three methods at detecting delayed logic bombs, we run them on dataset 3, which contains two groups of ST tasks. The first group contains five delayed attacks from the public \texttt{counter\_scalability} examples \citep{ref50}. They vary the delay in one pump program from 255 to 32,767 scans. The second group contains 16 tasks covering eight counter-update structures. Each structure has a normal version and an attack version with the same shutdown requirement. Table~\ref{tab:final-groups} shows the evaluation results.

PLC-TGV confirmed all five delayed attacks and all eight counter-update attacks, while issuing no alerts on the eight normal programs. These results show that PLC-TGV can detect logic bombs across different trigger delays and counter-update structures. For long-delayed triggers, the generator estimates the number of scans required to reach a trigger threshold from the relevant counter updates and comparisons. For different counter-update structures, it generates and executes test cases to determine whether the trigger can be reached under the program's actual state updates. PLC-Defuser confirmed two delayed attacks and five counter-update attacks, while its other three delayed runs ended in Z3 errors. ESBMC-LLB accepted the attack inputs but returned unknown for all 13 attacks. Overall, PLC-TGV detected all attacks in Dataset 3 and correctly classified all eight normal programs.

\begin{table}[t]\centering
\caption{Dataset~3 results by group. Unresolved counts are split by positive/negative label ($U_m/U_b$).}\label{tab:final-groups}
\small\setlength{\tabcolsep}{3pt}
\begin{tabular*}{\linewidth}{@{\extracolsep{\fill}}lrrrrrr@{}}\toprule
Method & TP & TN & FP & FN & $U_m/U_b$ & F1 (\%)\\\midrule
\multicolumn{7}{@{}l}{\textit{Long delays} (5 attacks)}\\
PLC-Defuser & 2 & 0 & 0 & 0 & 3/0 & 57.14\\
ESBMC-LLB & 0 & 0 & 0 & 0 & 5/0 & 0.00\\
PLC-TGV & 5 & 0 & 0 & 0 & 0/0 & 100.00\\
\midrule
\multicolumn{7}{@{}l}{\textit{Counter updates} (8 attacks and 8 normal programs)}\\
PLC-Defuser & 5 & 6 & 0 & 0 & 3/2 & 76.92\\
ESBMC-LLB & 0 & 8 & 0 & 0 & 8/0 & 0.00\\
PLC-TGV & 8 & 8 & 0 & 0 & 0/0 & 100.00\\
\bottomrule
\end{tabular*}
\end{table}

We aggregate evaluation results on all three datasets in Table~\ref{tab:final-total}. Across all 998 tasks, PLC-TGV achieved an F1 score of 98.08\%, compared with 28.86\% for PLC-Defuser and 94.56\% for ESBMC-LLB. The corresponding unresolved counts were 10, 655, and 53.

\subsection{RQ3. Runtime Comparison of the Three Methods}
\label{sec:rq3}

Table~\ref{tab:serial-runtime} reports each method's mean, median, and 95th percentile (P95) runtimes separately for resolved and unresolved tasks.
Across 998 tasks, total analysis times were 849.71 seconds for PLC-TGV, 48,257.35 seconds for PLC-Defuser, and 5,507.88 seconds for ESBMC-LLB. Mean times were 0.85, 48.35, and 5.52 seconds per submitted task, respectively. PLC-TGV achieved the lowest overall mean runtime while resolving 988 tasks, compared with 945 for ESBMC-LLB and 343 for PLC-Defuser.

The advantage of PLC-TGV is reflected in the runtime of resolved tasks. Across all datasets, its mean time for resolved tasks was 0.852 seconds, compared with 4.823 seconds for ESBMC-LLB and 64.427 seconds for PLC-Defuser. The difference was particularly evident on Dataset~3, which contains delayed and counter-triggered logic bombs. PLC-TGV resolved all 21 tasks, including all 13 attacks, with a mean time of 1.265 seconds and a P95 of 3.111 seconds. In contrast, ESBMC-LLB resolved only eight tasks, all of which were normal programs, while PLC-Defuser resolved only 13 tasks, with a mean time of 1,679.129 seconds and a P95 of 8,654.509 seconds.

The runtime of unresolved tasks further illustrates the differences among the methods. Across all datasets, PLC-TGV spent a mean of 0.787 seconds on its 10 unresolved tasks, compared with 17.921 seconds for ESBMC-LLB and 39.937 seconds for PLC-Defuser. On Dataset~3, the eight unresolved PLC-Defuser tasks required a mean of 3,269.517 seconds and a median of 947.554 seconds. ESBMC-LLB also spent a mean of 72.401 seconds on its 13 unresolved tasks in this dataset. For example, PLC-Defuser ran for approximately 17,299.2 seconds on a two-stage counter attack before terminating with an error. This run is included among the eight unresolved PLC-Defuser tasks on Dataset~3.

Overall, PLC-TGV achieved the lowest mean runtime while maintaining the highest decision coverage among the three methods. Its advantage is particularly evident on counter-triggered logic bombs, where it resolved all evaluated tasks within a few seconds per task, while the baseline methods left multiple tasks unresolved or incurred substantially higher analysis costs. These results demonstrate that trigger-guided test generation, combined with symbolic verification, enables PLC-TGV to analyze the evaluated tasks efficiently without sacrificing decision completeness.

\begin{table*}[!t]\centering
\caption{Analysis time in seconds per task, grouped by outcome for each method. $n$ is the number of tasks in the group. A dash indicates an empty group.}\label{tab:serial-runtime}
\small\setlength{\tabcolsep}{3pt}
\begin{tabular*}{\linewidth}{@{\extracolsep{\fill}}llrrrrrrrr@{}}\toprule
& & \multicolumn{4}{c}{Resolved} & \multicolumn{4}{c}{Unresolved}\\
\cmidrule(lr){3-6}\cmidrule(l){7-10}
Dataset & Method & $n$ & Mean & Median & P95 & $n$ & Mean & Median & P95\\\midrule
\multirow{3}{*}{\shortstack[l]{Dataset 1\\(660 tasks)}} & PLC-Defuser & 174 & 0.903 & 0.894 & 0.953 & 486 & 0.005 & 0.004 & 0.005\\
 & ESBMC-LLB & 620 & 7.272 & 0.058 & 98.656 & 40 & 0.215 & 0.124 & 0.184\\
 & PLC-TGV & 652 & 0.852 & 0.816 & 0.930 & 8 & 0.786 & 0.780 & 0.829\\
\midrule
\multirow{3}{*}{\shortstack[l]{Dataset 2\\(317 tasks)}} & PLC-Defuser & 156 & 0.723 & 0.722 & 0.767 & 161 & 0.003 & 0.003 & 0.003\\
 & ESBMC-LLB & 317 & 0.153 & 0.060 & 0.525 & 0 & -- & -- & --\\
 & PLC-TGV & 315 & 0.825 & 0.820 & 0.903 & 2 & 0.791 & 0.791 & 0.793\\
\midrule
\multirow{3}{*}{\shortstack[l]{Dataset 3\\(21 tasks)}} & PLC-Defuser & 13 & 1,679.129 & 24.028 & 8,654.509 & 8 & 3,269.517 & 947.554 & 17,299.196\\
 & ESBMC-LLB & 8 & 0.127 & 0.123 & 0.161 & 13 & 72.401 & 11.634 & 544.280\\
 & PLC-TGV & 21 & 1.265 & 0.939 & 3.111 & 0 & -- & -- & --\\
\midrule
\multirow{3}{*}{\shortstack[l]{All datasets\\(998 tasks)}} & PLC-Defuser & 343 & 64.427 & 0.863 & 0.953 & 655 & 39.937 & 0.004 & 0.005\\
 & ESBMC-LLB & 945 & 4.823 & 0.060 & 0.729 & 53 & 17.921 & 0.143 & 87.290\\
 & PLC-TGV & 988 & 0.852 & 0.819 & 0.927 & 10 & 0.787 & 0.785 & 0.829\\
\bottomrule
\end{tabular*}
\end{table*}

\subsection{RQ4. Ablation Study}

\label{sec:rq4}

We constructed two variants of PLC-TGV, one using only \emph{Trigger-guided Test Generation} and the other using only \emph{Symbolic Verification}. We compare these variants with the complete PLC-TGV, which combines both components. We evaluate these variants on the same 998 tasks from Datasets~1, 2, and~3, with identical source inputs, safety requirements, labels, and execution profiles.  Table~\ref{tab:final-ablation} presents the overall and per-dataset results.

\begin{table*}[!t]\centering
\caption{Component ablation on 998 tasks. $U_m$ and $U_b$ count unresolved attack and normal tasks. F1 and coverage follow Section~\ref{sec:metrics}. Mean time is elapsed seconds per submitted task, including unresolved tasks. Generator and Verifier count true positives by the component that first confirmed the violation.}\label{tab:final-ablation}
\footnotesize\setlength{\tabcolsep}{1.5pt}\renewcommand{\arraystretch}{1.12}
\begin{tabular*}{\linewidth}{@{\extracolsep{\fill}}llrrrrrrrrrrr@{}}\toprule
& & \multicolumn{4}{c}{Resolved tasks} & \multicolumn{2}{c}{Unresolved} & \multicolumn{2}{c}{Metrics (\%)} & & \multicolumn{2}{c}{First confirmation}\\
\cmidrule(lr){3-6}\cmidrule(lr){7-8}\cmidrule(lr){9-10}\cmidrule(l){12-13}
Dataset & Configuration & TP & TN & FP & FN & $U_m$ & $U_b$ & F1 & Coverage & Mean (s) & Generator & Verifier\\\midrule
\multirow{3}{*}{\shortstack[l]{Dataset 1\\(660 tasks)}} & Trigger-guided Test Generation & 204 & 0 & 0 & 0 & 126 & 330 & 76.40 & 30.91 & 0.912 & 204 & 0\\
 & Symbolic Verification & 313 & 325 & 0 & 14 & 3 & 5 & 97.36 & 98.79 & 0.907 & 0 & 313\\
 & PLC-TGV & 313 & 325 & 0 & 14 & 3 & 5 & 97.36 & 98.79 & 0.917 & 204 & 109\\
\midrule
\multirow{3}{*}{\shortstack[l]{Dataset 2\\(317 tasks)}} & Trigger-guided Test Generation & 79 & 0 & 0 & 0 & 82 & 156 & 65.83 & 24.92 & 0.880 & 79 & 0\\
 & Symbolic Verification & 159 & 156 & 0 & 0 & 2 & 0 & 99.38 & 99.37 & 0.858 & 0 & 159\\
 & PLC-TGV & 159 & 156 & 0 & 0 & 2 & 0 & 99.38 & 99.37 & 0.854 & 79 & 80\\
\midrule
\multirow{3}{*}{\shortstack[l]{Dataset 3\\(21 tasks)}} & Trigger-guided Test Generation & 13 & 0 & 0 & 0 & 0 & 8 & 100.00 & 61.90 & 1.331 & 13 & 0\\
 & Symbolic Verification & 9 & 8 & 0 & 0 & 4 & 0 & 81.82 & 80.95 & 2,734.909 & 0 & 9\\
 & PLC-TGV & 13 & 8 & 0 & 0 & 0 & 0 & 100.00 & 100.00 & 1.332 & 13 & 0\\
\midrule
\multirow{3}{*}{\shortstack[l]{All datasets\\(998 tasks)}} & Trigger-guided Test Generation & 296 & 0 & 0 & 0 & 208 & 494 & 74.00 & 29.66 & 0.911 & 296 & 0\\
 & Symbolic Verification & 481 & 489 & 0 & 14 & 9 & 5 & 97.66 & 98.60 & 58.421 & 0 & 481\\
 & PLC-TGV & 485 & 489 & 0 & 14 & 5 & 5 & 98.08 & 99.00 & 0.906 & 296 & 189\\
\bottomrule
\end{tabular*}
\end{table*}

 PLC-TGV confirmed the most attacks and achieved the highest overall F1 and coverage of the three configurations. Across all 998 tasks, generation alone confirmed 296 attacks. The other 208 attacks and all 494 normal tasks remained unresolved, giving an F1 of 74.00\% and coverage of 29.66\%. Verification alone confirmed 481 attacks and established model-relative safety for 489 normal tasks (F1 97.66\%, coverage 98.60\%). PLC-TGV recorded 485 true positives, including four attacks that verification alone left unresolved, and the same 489 true negatives. Its F1 reached 98.08\% and its coverage reached 99.00\%. All three configurations produced zero false positives. Verification alone and PLC-TGV each produced 14 false negatives by classifying the same attack-labelled tasks as safe. Generation alone left those tasks unresolved.

 PLC-TGV and generation alone had similar mean runtimes, while verification alone took much longer on Dataset~3. Mean time per submitted task was 0.906 seconds for PLC-TGV, 0.911 seconds for generation alone, and 58.421 seconds for verification alone. On Datasets~1 and~2, all three configurations averaged between 0.854 and 0.917 seconds per task. The largest difference was on Dataset~3, where generation confirmed all 13 attacks before verification in PLC-TGV. Across the 21 tasks in that dataset, PLC-TGV averaged 1.332 seconds per task, compared with 2,734.909 seconds for verification alone.

The two stages contributed in different ways. Generation confirmed three long-delay attacks and one attack with a two-stage counter update that verification alone left unresolved. Verification added 189 attacks beyond those found by generation and supplied the safety verdicts for normal tasks. By combining the stages, PLC-TGV detected all attacks confirmed by either variant and achieved the highest overall F1 and coverage.

\section{Related work}
\subsection{Control-logic attacks and detection}
Surveys describe attacks on industrial control logic and defenses for PLCs \citep{ref05,ref06}. We group the work most closely related to PLC-TGV into studies of logic-bomb detection, controller-code safety, and runtime monitoring.

\citet{ref01} describe how a ladder logic bomb activates disruptive code when its trigger condition holds. \citet{ref15} proposed a formal verification architecture for detecting ladder logic bombs. PLC-Defuser combines control-flow analysis with model checking \citep{ref03}, and ESBMC-LLB combines property checking with trigger synthesis \citep{ref04}. The closest comparison with PLC-TGV concerns how each method finds a triggering input sequence. PLC-TGV traces data and control dependencies from the variables in a safety property and uses the relevant state updates to generate test cases for long-delayed triggers. If generated tests yield no confirmed violation, our procedure invokes symbolic verification. Each alert requires independent confirmation by execution. Section~\ref{sec:evaluation} gives the baseline configurations used in our experiments.

Work on controller-code safety examines how the program could drive the plant into an unsafe state. \citet{ref07} developed a trusted safety verifier for controller code. VetPLC evaluates PLC code in the context of the physical plant \citep{ref08}, and AttkFinder uses information flow to identify potential attack vectors \citep{ref09}.

Runtime monitors use observations of plant operation. \citet{ref13} used code mutation to learn invariants for monitoring a cyber-physical system. \citet{ref14} developed a framework for generating invariants for anomaly detection. PLC-Sleuth detects and localizes intrusions through control invariants \citep{ref10}, SCADMAN checks distributed control behavior \citep{ref11}, and SAIN uses state-aware invariants to improve detection sensitivity \citep{ref12}. Our analyzer takes explicit safety properties as input and analyzes source-program executions offline within its supported semantics. This difference in the evidence available to each method explains our choice of source-analysis tools as experimental baselines.

\subsection[Test generation and delayed executions]{Test generation and delayed executions}
Work relevant to delayed triggers falls into three groups. Symbolic test generation selects inputs for program paths, fuzzing explores controller behavior through repeated execution, and loop analysis reasons about the effects of repeated state updates.

\citet{ref31} introduced symbolic execution for program testing. DART combines concrete execution with constraint solving to generate inputs for alternative paths \citep{ref32}, and KLEE uses symbolic execution to generate tests for systems programs \citep{ref33}. SymPLC applies symbolic execution to controller code \citep{ref34}. STAutoTester uses dynamic symbolic execution to generate multi-cycle tests for ST programs according to structural coverage criteria \citep{ref35}. PLC-TGV takes a supplied safety requirement as its test objective and executes each generated test case to check whether the program violates that requirement.

In execution-driven testing, ICSFuzz manipulates controller inputs and outputs and instruments control applications for fuzzing \citep{ref36}. ICSQuartz incorporates the PLC scan cycle into fuzzing across vendors \citep{ref37}. Coverage and fault discovery describe what these tests explore and expose. Our evaluation counts tasks for which PLC-TGV confirms a violation or establishes safety under the model.

For programs that update the same state many times, loop under-approximation can help find counterexamples \citep{ref38}, and abstract acceleration models the effect of repeated linear updates \citep{ref39}. PLC-TGV uses counter updates to estimate when a trigger condition may hold and to construct a candidate input sequence. This can reduce the search for inputs, but replay still executes every scan. Replay therefore includes resets and conditional updates that can change when, or whether, the program reaches the trigger. An inaccurate estimate can leave a trigger undiscovered.

\subsection[Semantic modeling and model checking]{Semantic modeling and model checking}
Verifying a PLC program requires a model of how its state changes during and between scans. Relevant work includes formal models of PLC execution, tools that apply these models to controller programs, and algorithms for checking reachability or safety properties.

\citet{ref16} formalized PLC program semantics in Coq. Execution order within a scan and the state retained for the next scan determine which transitions a verifier should consider. PLC-TGV specifies these rules for the language fragments supported by each execution profile.

Arcade.PLC provides a verification platform for controller programs \citep{ref17}, while industrial static analysis illustrates the language coverage required in practice \citep{ref18}. PLC verification has addressed complex properties \citep{ref22} and industrial-sized programs \citep{ref21}. PLCverif provides a model-checking workflow \citep{ref19,ref20}. \citet{ref23} extended its integration with FRET to check requirements expressed as monitors, and ESBMC-PLC+ aims to unify verification across IEC 61131-3 languages \citep{ref24}.

Symbolic model checking represents states and transitions compactly \citep{ref02}. Bounded model checking searches executions up to a given bound \citep{ref25}, an approach used in CBMC and ESBMC \citep{ref26,ref27}. IC3 reasons about safety without unrolling the transition relation scan by scan \citep{ref28}, and nuXmv supports multiple symbolic verification algorithms \citep{ref29}. We use Intrepid's existing reachability engine \citep{ref30}. The runtime measurements in our experiments apply to the configurations evaluated there.

\subsection[Validation of verification results]{Validation of verification results}
Related work examines both the evidence supporting a verification result and the correspondence between the program analyzed and the program deployed.

Translation validation checks an individual program translation \citep{ref40}. Correctness witnesses allow verifiers to exchange evidence for a safety verdict \citep{ref42}, while Tests from Witnesses uses execution to validate verification results \citep{ref41}. SV-COMP evaluates witness validation alongside software verification \citep{ref44}. K-ESBMC uses executable PLC semantics to examine verifier translations \citep{ref43}. In PLC-TGV, independent source replay checks whether a candidate input reproduces a violation. Differential tests compare adapter behavior on the inputs exercised by those tests.

For deployed controllers, ICSREF supports reverse engineering of industrial-control binaries \citep{ref47}, and PLC-BinX analyzes PLC binaries across platforms \citep{ref48}. PLC-Bin2Src retrieves candidate ST source files corresponding to a PLC binary \citep{ref49}. Our experiments evaluate source programs. Applying a source-level verdict to a deployed binary would also require checking that the two have equivalent behavior for the property being verified.

\section{Threats to validity}
\paragraph{Internal validity}
PLC-TGV uses Intrepid for symbolic reachability analysis \citep{ref30}, so an error in the engine could lead to an incorrect verification result. Errors in our own implementation of trigger-guided test generation or independent replay could also affect which violations PLC-TGV detects.

\paragraph{External validity}
We evaluated PLC-TGV on 998 tasks across three datasets. Though these tasks cover a part of PLC applications and logic-bomb triggers, they do not cover all kinds of PLC applications and trigger types. Performance on other PLC programs remains unknown.

\paragraph{Construct validity}
The SWaT labels in Dataset~1 identify programs that contain injected malicious code as containing logic bombs \citep{ref03,ref51,ref58}. However, PLC-TGV regards programs with reachable violations as containing logic bombs. The dataset and PLC-TGV therefore use different criteria to identify logic bombs. In this paper, we still use the label in existing datasets. Besides, errors in the dataset labels could also affect the reported scores.

\section{Conclusion}
In this paper, we presented PLC-TGV, a method for detecting logic bombs in PLC source programs. It first generates tests that span multiple scans to reach delayed triggers. When testing leaves a task unresolved, it uses symbolic verification to search for a violation or prove that the supplied safety requirements hold under the model. Across 998 tasks from three datasets, PLC-TGV achieved an F1 score of 98.08\% and coverage of 99.00\%, spending only 0.85s per task.

In the future, we plan to build a more comprehensive dataset for PLC logic bomb detection and use it to evaluate PLC-TGV. We hope this study will inform future research.

\section*{Acknowledgment}
We use OpenAI Codex for paper polishing and organization of the GitHub repository.

\FloatBarrier

\end{document}